\newif\ifnatbib
\natbibfalse
\documentclass[a4paper,10pt]{article}

\usepackage{calc,xspace}
\usepackage[english]{babel}
\usepackage[T1]{fontenc}
\usepackage{textcomp}

\usepackage{multicol}

\usepackage{caption}
\usepackage[a4paper, noheadfoot, hmargin=2cm, vmargin={2.2cm,2cm}]{geometry}
\usepackage[small,bf]{titlesec}
\usepackage{wrapfig}

\usepackage{placeins}
\usepackage{dblfloatfix}

\usepackage{graphicx,color}
\usepackage[intlimits]{amsmath}
\usepackage{amssymb}

\ifnatbib
\usepackage{natbib}
\else
\usepackage[sort,space]{cite}
\fi

\DeclareCaptionLabelSeparator{dot}{: }
\makeatletter
\let\@afterindentfalse\@afterindenttrue
\@afterindenttrue
\makeatother

\newcommand{\ms}{\ensuremath{\text{m\,s}^{-1}}\xspace}
\newcommand{\rhoref}{\ensuremath{\rho_{l0}}\xspace}
\newcommand{\kgmdrei}{\ensuremath{\text{kg}\,\text{m}^{-3}}\xspace}%

\newcommand{\mpunkt}{\quad\text{.}}%
\newcommand{\mkomma}{\quad\text{,}}%

\newcommand{\pabl}[3][]{\ensuremath{\dfrac{\partial^{#1} #2}{\partial #3^{#1}}}\xspace}

\newcommand{\ekinten}{\dot{E}_{kin}\xspace}
\newcommand{\ekintenwp}{\left.\dot{E}_{kin}\right|_{wp}\xspace}

\newcommand{\ekintenkwp}{\left.\dot{E}_{kin,k}\right|_{wp}\xspace}
\newcommand{\ekingridten}{\dot{E}_{kin,grid}\xspace}

\newcommand{\ekingridtenk}{\dot{E}_{kin,grid,k}\xspace}

\newcommand{\tketenk}{\left.\dot{TKE}_{k}\right|_{wp}}
\newcommand{\ekintenpcwp}{\left.\dot{E}_{kin,pc}\right|_{wp}\xspace}

\newcommand{\refN}[1]{(\ref{#1})\xspace}%

\newcommand{\abb}[1]{Fig.~\ref{#1}\xspace}
\newcommand{\glg}[1]{Eq.~\refN{#1}\xspace}

\ifnatbib
\newcommand{\citeP}[1]{\citet{#1}} 
\newcommand{\citeNPK}[1]{\citeauthor{#1}, \citeyear{#1}} 
\else
\newcommand{\citeP}[1]{\cite{#1}}
\newcommand{\citeNPK}[1]{\cite{#1}}
\fi

\newcommand{\mytitle}{
  \vspace*{0em}
    \parbox{\textwidth}{
      \centering\Large\textbf{
        A Simple Parameterization of Drag Forces Induced by Large Wind 
        Farms for Numerical Weather Prediction Models}
    }\\[2mm]
    \begin{center}
    \parbox[t]{\linewidth*\real{0.28}}{\centering Ulrich Blahak\\Kleinostheim, Germany\\ulblahak@web.de}
    \parbox[t]{\linewidth*\real{0.35}}{\centering Bernd Goretzki\\EWC Weather Consult, Germany\\goretzki@wetter-jetzt.de}
    \parbox[t]{\linewidth*\real{0.35}}{\centering Jon Meis\\EWC Weather Consult, Germany\\jon.meis@weather-consult.com}\hfill
    \end{center}
\vspace*{3mm}
}

\begin{document}

\twocolumn[\mytitle]

\section{Abstract}
\label{sec:abstract}

This paper describes the development of a relatively simple new parameterization of wind turbine induced drag forces
for use in todays state-of-the-art mesoscale (''high resolution'') numerical weather prediction models.
The parameterization is developed for the typical situation where several of the
wind turbines of a large wind farm are contained within one vertical column of model grid boxes of the
atmospheric model, but in the vertical, several model layers intersect the
rotor area. The entire wind farm may span over several adjacent model grid columns.

This parameterization can be used to simulate the feedback of the
additional drag forces caused by large
wind farms on the atmospheric background flow (e.g., wake region, mean flow
within wind farms). 
First results of an idealized simulation study  using the Weather Research and
Forecast Model (WRF) are shown in the
paper. After further refinement and tuning, this model system might also become a
feasible tool for offshore wind energy forecasting.\\[\baselineskip]
\textbf{Keywords:} wind turbine drag, parameterization, meso\-scale model, 
mean flow within wind farms, wake region, feedback to background flow, power output forecasting.

\section{Introduction}
\label{sec:intro}

Todays wind turbines for wind power generation are very efficient in transforming
the kinetic energy flow $P_{atmo}$ through their rotor area into electrical power. As
a rule of thumb, about 40 - 50~\% of this flow is ''harvested''. In turn, this
energy amount is lost to the atmospheric flow, causing a significant deceleration in the
vicinity of the wind turbine, (e.g., downstream wake flow), as investigated in
many studies, e.g., by means of simple analytical models (e.g.,
\ifnatbib
\citeNPK{emeis1993}; 
\citeNPK{frandsen1992})
\else
\citeNPK{emeis1993,frandsen1992})
\fi
or by wind farm wake models as used in
\citeP{grady2005} or by very detailed and very costly numerical CFD
simulations (e.g., \citeNPK{migoya2007}). 
Nowadays, it is planned to install collections of many wind turbines
distributed over large areas, e.g., off-shore wind farms in the North
Sea. 

From the above, it is immediately clear that such huge wind farms are an
important sink of kinetic energy within the planetary boundary layer (PBL) and
may have to be considered in atmospheric flow modeling, like numerical weather
prediction (NWP). On the other hand, the atmospheric flow modification might also
have implications for the wind power generation itself. For example, the increased roughness
might, aside from the wind speed reduction in the vicinity of the farm, 
lead to changes of the wind direction within the boundary layer, caused
by changes in the balance of inertia, friction and coriolis
force. Loosely speaking, a very large wind farm may ultimately be able to affect the track of a
cyclonic storm, at least in its details.

To investigate such feedbacks of wind farms to the ambient flow,
todays detailed high resolution NWP-Models seem to be an adequate
tool, with their typical horizontal grid spacings of
1~- 5~km and typical vertical layer spacing on the order of 10~- 50~m within the
planetary boundary layer (PBL), along with suitable parameterizations of
atmospheric turbulence.

The purpose of this paper is therefore to
develop a simple and efficient new parameterization of wind turbine induced drag
forces for these NWP models, which could be also used for a more accurate prediction
of wind statistics. The use of this parameterization together with an NWP
model is viewed as an efficient way of incorporating the bulk feedback of wind
farms on the atmospheric flow.

It is planned for the future to generalize the parameterization to allow 
also for detailed simulations of the wake- and gap-flows inbetween
neighbouring turbines, a task which is currently usually performed either by
(heuristic) wake flow models or by stand-alone CFD codes in LES mode, without
back-coupling to the atmospheric flow. Such simulations are very useful to
determine/project/forecast the power output of wind farms. 
Because the newest generation of NWP 
models often allows for LES simulations with
grid spacings down to 10~m or so, providing at the same time nesting options and
back-coupling to the larger-scale flow, these models would be ideal tools for detailed wind farm
power output projections, using such a generalized
parameterization of turbine drag.

\section{Simple parameterization of wind turbine drag}
\label{sec:simple}

The parameterization for the specific momentum tendencies for the horizontal wind
components is developed from the
power output curve $P$ from wind turbines, which is tabulated for each wind turbine
type as a function of $v_{rh}$, the wind speed at
rotor hub height.
It is common practice to relate $P$ to a ''typical'' kinetic energy
flow through the rotor area by
\begin{equation}
  \label{eq:1}
  P(v_{rh})\ =\ C_p\dfrac{\rhoref}{2}v_{rh}^{3} \dfrac{\pi}{4}d_{r}^{2}
\end{equation}
thereby defining the total efficiency coefficient $C_p$ in the usual way. $\rhoref$ is
taken as a reference air density, usually $\rhoref=$ 1.225~\kgmdrei, $d_r$
represents the diameter of the wind turbine rotor. Note that the above ''typical''
kinetic energy flow might not represent the ''true'' kinetic energy
flow in the presence of a nonlinear vertical wind profile. Also note that
$P(v_{rh})$ is determined by measurements over longer times and implicitly
may contain local ''specialities'' of the wind profile at the measuring site.

$C_p$ can be split up into an aerodynamic part $C_a$ (efficiency of harvesting
the kinetic energy flow through the rotor area) and the 
loss factor $\eta_{elmech}$ due to mechanical
friction within the wind turbine and electrical losses caused by, e.g., current
converters. The resulting $C_p=C_a\eta_{elmech}$. $C_a$ depends on the aerodynamic
properties of the rotor blades as well as on how/ if the turning velocity is
regulated depending on wind speed by, e.g., angle of attack variations.

If we assume that the turning velocity regulation is solely a function of wind
speed, the power output curve is fairly reproducible and it is possible to
derive a formula for $C_a$, which can be used to describe the actual
atmospheric power loss $\ekintenwp$,
\begin{equation}
  \label{eq:2}
  C_a(v_{rh})\ =\ \dfrac{P(v_{rh})}{\eta_{elmech}\dfrac{\rhoref}{2}v_{rh}^{3}
    \dfrac{\pi}{4}d_{r}^{2}}
\end{equation}
if it is assumed that $C_a$ itself is independent of the actual air density $\rho_l$,
(which might deviate from $\rhoref$) and that the power curve has been
normalized to $\rhoref$. $C_a$-values of modern wind turbines reach up to
0.45 - 0.55, nearly reaching Betz's well-known theoretical maximum value of
 $C_{a,max}= \frac{16}{27}$ (0.593). Typical values
for $\eta_{elmech}$ are in the range 0.85~-- 0.95 and depend, e.g., on
the presence/ absence of a mechanical gear and on the efficiency of the output
current converter.

\begin{figure*}[t]
  \centering
  \includegraphics[width=\linewidth*\real{0.45}]{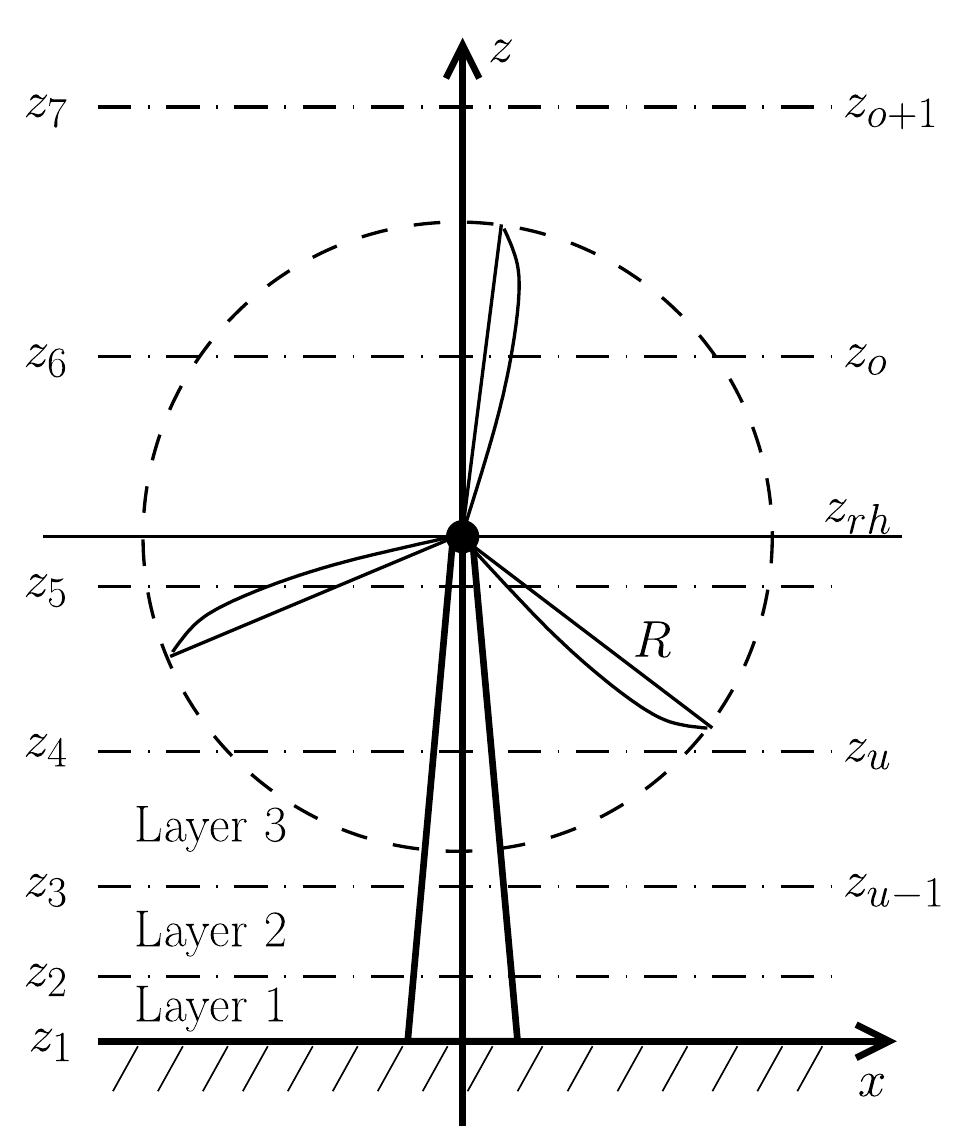}
  \caption{\label{fig:1}Schematic depiction of a wind turbine and a typical vertical grid
    configuration of a mesoscale model. The indexing of the layers is from bottom to top,
    $z_{rh}$ is the rotor hub height, $R$ is the rotor radius and the
    $x$-$z$-coordinate system is used to derive the circle segment areas in \glg{eq:7}.}
\end{figure*}

If $E_{kin}$ represents the total kinetic
energy within a volume of the atmosphere enclosing one wind turbine, then the
instantaneous time rate of atmospheric energy loss due to wind power production is
\begin{equation}
  \label{eq:3}
  \ekintenwp=\,-\dfrac{P(v_{rh})}{\eta_{elmech}}\approx\ -\,C_a(v_{rh})
  \,\iint_{A_r}\dfrac{\rho_l}{2}v_h^{3} dA\mkomma
\end{equation}
disregarding the form drag of the wind turbine pole and some ''non-productive'' drag
of the rotor blades and replacing the ''typical'' kinetic energy flow in
\glg{eq:2} by the actual one, integrated over the rotor area $A_r$ assumed
perpendicular to the flow.

For the purpose of parameterizing wind turbine induced drag forces for atmospheric
flow models, the above
volume is defined as a vertical column of model grid boxes. Then, the general
formulation of the total volume kinetic energy tendency is
\begin{equation}
\begin{split}
  \label{eq:4}
  \ekinten=\pabl{}{t}\,\int_{\Delta x}\int_{\Delta y}\ 
  \Bigg(\,\sum_{k=1}^{N_k}\int_{z_k}^{z_{k+1}}\ 
    \dfrac{\rho_l(x,y,z,t)}{2}\,(u(x,y,z,t)^2\,+\\
    v(x,y,z,t)^2+w(x,y,z,t)^2)\,dz\,\Bigg)dy\,dx
  \mkomma
\end{split}
\end{equation}
assuming horizontal homogeneous flow within the model grid boxes.
$x$, $y$ and $z$ are the usual spatial cartesian model coordinates, $u$, $v$, $w$
are the corresponding physical cartesian wind components, $\Delta x$ and $\Delta y$ are the
horizontal grid distances of the model, and $z_k$, $z_{k+1}$ represent the
lower and upper boundary heights of the grid box with vertical index $k$ 
(increasing from bottom to top, see \abb{fig:1}).
$N_k$ is the number of vertical model layers ($N_k$+1 height boundaries).

For simplicity, we assume furtheron that $u$, $v$, $w$ are the non-turbulent, average (in
the Reynolds- or in the Hesselberg-sense) and horizontally homogeneous velocity components, and
$\ekinten$ is the corresponding
kinetic energy tendency of the mean flow, furtheron named $\ekingridten$.

If it is further assumed that only the horizontal wind 
component $v_h$ ($v_h^2=u^2+v^2$) is affected
by wind turbine drag and identifying  $v_h$ by its
model grid point values (box averages),
\begin{align}
  \label{eq:5}
  \ekingridten &\approx \int_{\Delta x}\int_{\Delta y}\ 
  \left(\,\sum_{k=1}^{N_k} \pabl{}{t}\,\left(
    \dfrac{\rho_{lk}}{2}\,v_{hk}^2\,\right)\,(z_{k+1}-z_k)\,\right)\,dy\,dx\nonumber\\
  &\approx \int_{\Delta x}\int_{\Delta y}
  \left(\,\sum_{k=1}^{N_k}
    \rho_{lk}\,v_{hk}\,\pabl{v_{hk}}{t}\,(z_{k+1}-z_k)\,\right)\,dy\,dx
  \mpunkt
\end{align}
$\rho_{lk}$ and $v_{hk}$ represent the average air density and
horizontal wind component within grid box $k$ (grid point values), assuming time
constant $\rho_{lk}$ within the grid box, which is an approximation.

As a reasonable simplification we assume that only the height layers, which intersect with
the rotor area, are affected by wind turbine drag forces, so that, expanding the horizontal integrals,
\begin{equation}
  \label{eq:5a}
  \ekingridten \approx \left(\sum_{k=u-1}^{o}
    \rho_{lk}v_{hk}\pabl{v_{hk}}{t}(z_{k+1}-z_k)\right)\Delta
  x\,\Delta y\,\text{.}
\end{equation}

The right hand side of \glg{eq:3} can be formulated similarly by defining the
horizontal areal density function of wind turbines $f(x,y)$ (local number of
wind turbines per area). $f(x,y)$ is assumed to be constant within a model grid
box, so that it can be written as $f_{ij}$, $i$ and $j$ beenig the horizontal
model indices of the grid box. The total number of wind turbines over a larger area
is obtained by horizontal aereal integration.
With this, the right hand side of \glg{eq:3} becomes
\begin{multline}
  \ekintenwp \approx - \int_{\Delta x}\int_{\Delta y}
  C_a(v_{rh}^{(ij)})f(x,y) \\ \left(
    \iint_{A_R}\dfrac{\rho_l}{2}v_h^{3} dA\right)dy\,dx\\
  \label{eq:6}
  = - \underbrace{\dfrac{C_a(v_{rh}^{(ij)})f_{ij}}{2}\Delta x\,\Delta y}_{:=g_{ij}}\ \left(
    \iint_{A_R}\rho_lv_h^{3} dA\right)
  \mkomma
\end{multline}
where $v_{rh}^{(ij)}$ represents the windspeed at rotor height within
grid box~$ij$. $A_R$ is the rotor area with radius $R$ (see \abb{fig:1}),
assumed perpendicular to the wind direction. In that way, $C_a$ is assumed
constant throughout the rotor area, which is a further approximation.
Again, if $v_h$ is replaced by
its model grid point value $v_{hk}$ assumed constant within grid box $k$, then this is
\begin{multline}
  \label{eq:7}
  \ekintenwp \approx -g_{ij} \left[
    2\,\rho_{lu-1}\,v_{hu-1}^{3}\,I(z_{rh}-R,z_u)\ + \right.\\ \left.
    2\,\sum_{k=u}^{o-1}\left(\rho_{lk}\,v_{hk}^{3}\,I(z_k,z_{k+1})\right)\ +\right.\\ \left.
    2\,\rho_{lo}\,v_{ho}^{3}\,I(z_o,z_{rh}+R)\,
  \right]
  \mkomma
\end{multline}
with the circle segment area integrals $I(z_a,z_b)$ defined as
\begin{multline}
  \label{eq:8a}
  I(z_a,z_b) = \int_{z_a}^{z_b}\,\int_{0}^{\sqrt{R^2-(z-z_{rh})^2}}dx\,dz\\
  = \dfrac{R^2}{2}\Bigg[\arccos\left(\dfrac{z_a-z_{rh}}{R}\right)-
    \arccos\left(\dfrac{z_b-z_{rh}}{R}\right)\ +\\
    \left(\dfrac{z_b-z_{rh}}{R}\right)\sqrt{1-\left(\dfrac{z_b-z_{rh}}{R}\right)}\ \ -\\
    \left(\dfrac{z_a-z_{rh}}{R}\right)\sqrt{1-\left(\dfrac{z_a-z_{rh}}{R}\right)}\ 
    \Bigg]
  \mpunkt
\end{multline}
Indices $_u$ and $_o$ denote the lowest and uppermost model height level
boundary which is contained within the rotor area (see \abb{fig:1}). 

Equating \glg{eq:7} and (\ref{eq:5a}), i.e., assuming $\ekingridten=\ekintenwp$,
 and further equalizing the terms for
each single height layer on the left- and righthand sides leads to the
desired parameterization of the $v_{hk}$-tendency for each layer intersected
by the rotor area ($k_u$ to $k_o$),
\begin{equation}
  \label{eq:9}
  \left.\pabl{v_{hk}}{t}\right|_{\text{wtdrag}} = -\,
  \dfrac{C_a(v_{rh}^{(ij)})\,f_{ij}\,v_{hk}^{2}\,I(z_k,z_{k+1})}{z_{k+1}\,-\,z_k}
  \mpunkt
\end{equation}
Splitting of the $v_{hk}$-tendency into $u_{k}$- and $v_{k}$-components in a
way that preserves the horizontal wind direction leads to
\begin{align}
  \label{eq:10a}
  \left.\pabl{u_{k}}{t}\right|_{\text{wtdrag}} &= 
  \dfrac{u_{k}}{v_{hk}}\,\left.\pabl{v_{hk}}{t}\right|_{\text{wtdrag}}\\
  \label{eq:10b}
  \left.\pabl{v_{k}}{t}\right|_{\text{wtdrag}} &=
  \dfrac{v_{k}}{v_{hk}}\,\left.\pabl{v_{hk}}{t}\right|_{\text{wtdrag}} 
  \mpunkt
\end{align}
which can finally be implemented into a mesoscale atmospheric model.

In this way, the wind power energy production is determined by and reduces exclusively the kinetic energy
of the mean (grid scale) flow and induces wind shear. It is then left to the numerical flow model to
counteract the local energy- and momentum deficit by shear-generated turbulent
diffusion.

In reality, energy is also taken from the
subscale turbulent motions, and the wind turbines themselves generate vorticity and
turbulent kinetic energy. Moreover, subscale wind flow inhomogeneities caused
by gap flows inbetween and wake structures downstream of wind turbines are not
resolved in full detail, if the horizontal grid spacing is considerably larger than
the rotor diameter. Such details may however be important for the wind
power output of the turbines.

A simple method to approximately take into account at least the effect of subscale kinetic energy
production by the wind turbine rotors (which may feed back to the model's
turbulence closure, if the latter is $TKE$-based), is devised in the
following. 

If we define a spatial Hesselberg (density weighted) average,
\begin{equation}
  \label{eq:11}
  \widehat{\left(\phi\right)}\ =\ 
  \dfrac{\iiint_{V_k}\,\rho_l\,\phi\,dV}{\iiint_{V_k}\,\rho_l\,dV}\ =\ 
  \dfrac{\iiint_{V_k}\,\rho_l\,\phi\,dV}{M_k}
\end{equation}
($\phi$ representing $u$, $v$ and $w$) and
\begin{equation}
  \label{eq:12}
  \overline{\rho_l}\ =\ \dfrac{\iiint_{V_k}\,\rho_l\,dV}{V_k}
\end{equation}
with $dV=dx\,dy\,dz$, $V_k=\Delta x\Delta y(z_{k+1}-z_{k})$ and $M_k=\overline{\rho_l}\,V_k$,
such that as usual
\begin{equation}
  \label{eq:13}
  \phi\ =\ \widehat{\phi}\ +\ \phi''\quad,\quad\widehat{\phi''}\ =\ 0\mkomma
\end{equation}
then we can split the kinetic energy in each grid box into a mean and a
subgrid scale contribution,
\begin{multline}
  \label{eq:14}
  E_{kin,k} =
  \int_{\Delta x}\int_{\Delta y}\int_{z_k}^{z_{k+1}}
  \dfrac{\rho_l}{2}\,(u^2+v^2+w^2)\,dz\,dy\,dx
  \ =\\
  \left(\dfrac{\widehat{u}^2+\widehat{v}^2+\widehat{w}^2}{2} +
  \dfrac{\widehat{u''^2}+\widehat{v''^2}+\widehat{w''^2}}{2}\right)\,\overline{\rho_l}V_k
  \mpunkt
\end{multline}
The first term on the right hand side is identified as the mean (grid scale)
contribution to the kinetic energy ($E_{kin,grid,k}$), and the second term represents the $TKE$
within grid box~$k$ ($TKE_k$). We are interested in the local time rate of change of
the kinetic energy, and renaming the grid scale quantities with index~$_k$,
this is
\begin{multline}
  \label{eq:15}
  \pabl{}{t}\,E_{kin,k} = 
  \pabl{}{t}\,\Bigl(\underbrace{\dfrac{u_k^2+v_k^2+w_k^2}{2}\,\rho_{lk}V_k}_{E_{kin,grid,k}}\Bigr)\ +\\ 
  \pabl{}{t}\,\Bigl(\underbrace{\dfrac{\widehat{u''^2}+\widehat{v''^2}+\widehat{w''^2}}{2}}_{TKE_k}\,\rho_{lk}V_k\Bigr)\mpunkt
\end{multline}
Note that $TKE$ is defined as per unit mass, which is customary in turbulence
modeling, whereas $E_{kin,grid,k}$ is defined per grid box volume, as is the
tendendy of the grid scale kinetic energy in \glg{eq:5a}.

\glg{eq:15} motivates to simply parameterize the increase of $TKE_k$ due to
wind turbines as beeing
proportional to the decrease of total kinetic energy due to wind turbines,
\begin{align}
  \label{eq:16}
  \rho_{lk}\,V_k\,\tketenk\ =\ -\alpha\ \ekintenkwp
  \mkomma
\end{align}
so that the gridscale kinetic energy time tendency is larger by the
factor $(1+\alpha)$ compared to the tendency of total kinetic energy removed
from the atmosphere by the wind turbines,
\begin{equation}
  \label{eq:17a}
  \ekingridtenk = (1+\alpha)\,\ekintenkwp\\
\end{equation}
\vspace*{-2em}
\begin{multline}
  \label{eq:17b}
  \ekingridten = \sum_{k=u-1}^{o}\,\ekingridtenk\ =\ \\
  (1+\alpha)\sum_{k=u-1}^{o}\ekintenkwp =\\ (1+\alpha)\,\ekintenwp
  \mpunkt
\end{multline}
$\alpha$ represents 
the additional kinetic energy conversion from grid scale to subgrid
scale. The such refined wind turbine drag parameterization is obtained by 
plugging \glg{eq:5a} into the lefthand side and \glg{eq:6} into the righthand
side of \glg{eq:17b} and again by equating the terms for each single height level.
Under the same approximations that led to \glg{eq:9}, the parameterization 
of wind turbine drag induced $v_{hk}$-tendendy in each rotor
intersecting model height level then becomes
\begin{multline}
  \label{eq:18}
  \left.\pabl{v_{hk}}{t}\right|_{\text{wtdrag,tke}}\ =\\-\,(1\,+\,\alpha)\ 
  \dfrac{C_a(v_{rh}^{(ij)})\,f_{ij}\,v_{hk}^{2}\,I(z_k,z_{k+1})}{z_{k+1}\,-\,z_k}
  \mkomma
\end{multline}
replacing \glg{eq:9}. The corresponding source term for $TKE$, which might be
coupled to the $TKE$-budget of the NWP-model (if present), reads
\begin{align}
  \label{eq:19}
  \tketenk =\ \,\alpha\ 
  \dfrac{C_a(v_{rh}^{(ij)})\,f_{ij}\,v_{hk}^{3}\,I(z_k,z_{k+1})}{z_{k+1}\,-\,z_k}
  \mpunkt
\end{align}

Because of deviations of the apparent wind profile in the model
simulation from the underlying mean profile which went into the measured power curve $P(v_{rh})$
and because of the various approximations drawn to derive the above
parameterization, the ''true'' kinetic energy removal tendency in \glg{eq:7} (consistent with the
parameterized velocity tendency) is not exactly equal to the energy removal
tendency given by the power output curve as function of rotor height
windspeed, normalized to the actual air density at rotor height $\rho_{rh}$,
which is
\begin{equation}
  \label{eq:20}
  \ekintenpcwp\ =\ -\dfrac{P(v_{rh})\,f_{ij}\,\rho_{rh}\,\Delta x\,\Delta y}{\rhoref\,\eta_{elmech}}\mpunkt
\end{equation}
To correct for this, the above tendencies (Equations~\refN{eq:7}, \refN{eq:9},
\refN{eq:18} and \refN{eq:19}) may be further multiplied by the ratio
\begin{equation}
  \label{eq:21}
  \dfrac{\ekintenpcwp}{\ekintenwp}\qquad
  \begin{matrix}\text{(from \glg{eq:20}}\\[1em]\text{(from \glg{eq:7}}\end{matrix}\mpunkt
\end{equation}

The simulated power generation per grid column $P_{sim}$ is then given as
\begin{equation}
  \label{eq:22}
  P_{sim}\ =\ \dfrac{P(v_{rh})\,f_{ij}\,\rho_{rh}\,\Delta x\,\Delta y}{\rhoref}\mpunkt
\end{equation}
Note that the normalization of $\ekintenpcwp$ and $P_{sim}$ with the air
density ratio $\rho_{rh}/\rhoref$ is based on the assumption that $C_a$ is independent of air
density and on the fact that the kinetic energy flux is proportional to the
air density. $\rho_{rh}$ is regarded as a suitable average value over the rotor area.

Now all that is left is finding an appropriate value for $\alpha$.
For the first tests reported in the next section, $\alpha$ has been
tentatively set to 0.2. A better estimate of this parameter might in future
come from evaluations of very detailed direct numerical simulations of rotor
flow, as in 
\ifnatbib
\citeP{jiminez2007}, \citeP{gross2009} or \citeP{troldborg2010}.
\else
\citeP{jiminez2007,gross2009,troldborg2010}.
\fi
However, some limiting
values for $\alpha$ can be given. First, $\alpha>0$ seems reasonable
($TKE$-production by the flow around the rotor blades larger than
$TKE$-transfer to the blades). Second,
from an energetical standpoint, there cannot be more kinetic energy
loss caused by wind turbine power- and $TKE$-production than
there is energy flux impinging on the rotor area.
Therefore, within the framework of our parameterziation, the reasonable limits for $\alpha$ are
\begin{equation}
  \label{eq:19a}
  0\ \le \alpha\ \le\ \dfrac{1-C_a}{C_a}\ =\ \dfrac{\eta_{elmech}-C_p}{C_p}
\end{equation}
In case of using a constant value of $\alpha$ in the parameterization (from a
physical standpoint it should probably better depend on the windspeed), the
maximum allowable $\alpha$ can be computed by using $C_{p,max}$ from the
power output curve of the wind turbines, because $(\eta_{elmech}-C_p)/C_p$
is a strictly monotonic decreasing function of $C_p$. For example, if
$C_{p,max}=$~0.5 and $\eta_{elmech}=$~0.9, then $\alpha\le$~0.8. In light of
this, our $\alpha=$~0.2 seems to be a reasonable choice.

%\vspace*{0.5\baselineskip}

\begin{figure}[b]
\centering
\includegraphics[width=\linewidth*\real{0.85},height=\linewidth*\real{1.05}]{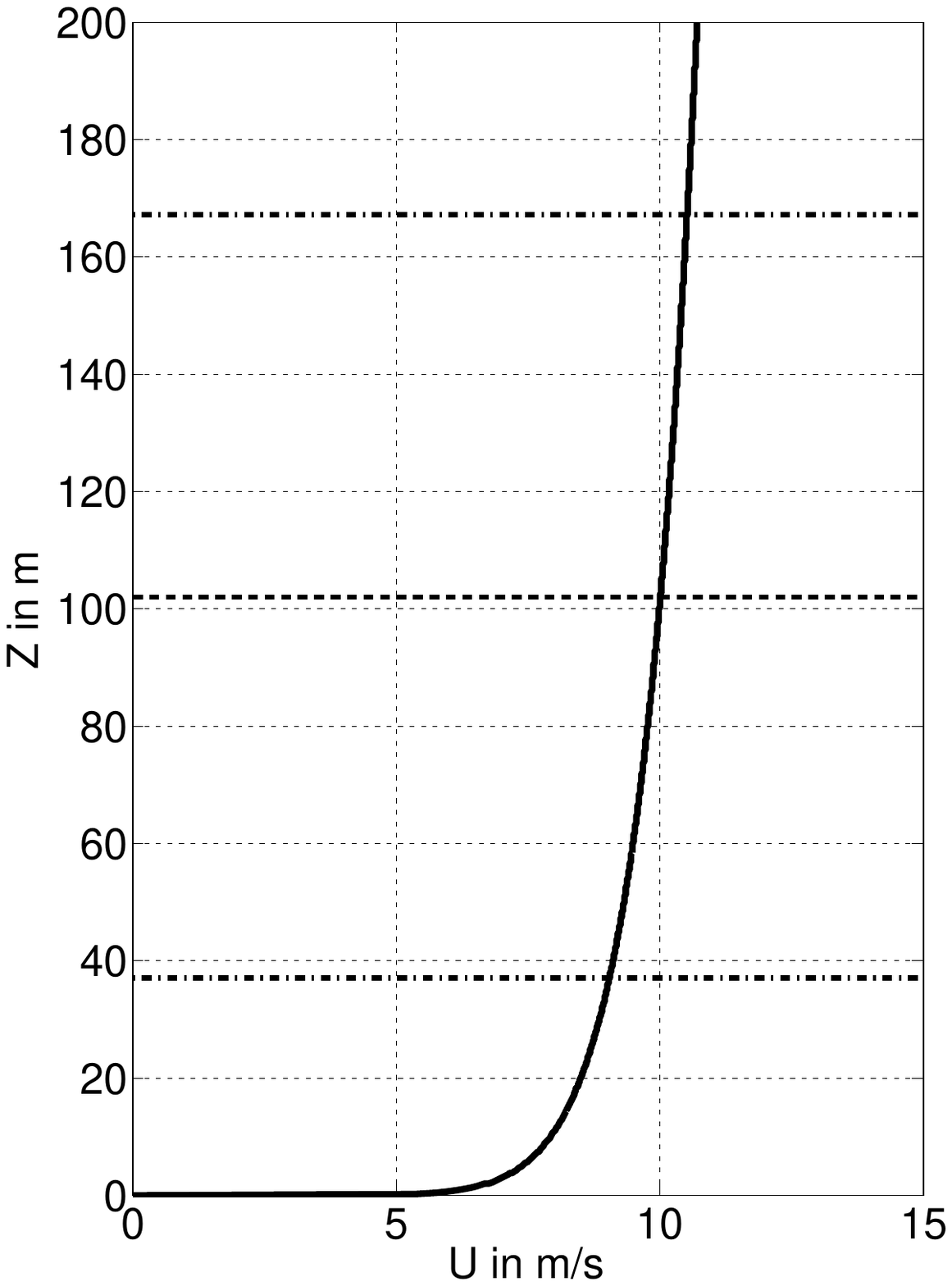}
\caption{\label{fig:2}Initial profile of wind speed as function of
    height~$z$ in m. The wind direction at all heights is from West
    (pos. $x$-direction). Horizontal dashed lines indicate rotor bottom-,
    hub- and top-heights of the Multibrid M5000 wind turbine.}
\end{figure}

If, at a specific location, there is a mix of several types of wind turbines, then
simply the tendencies for each type have to be calculated and summed up to the
total tendency in each influenced height layer, using the appropriate areal density
function $f$ for each single type. 

Todays weather forecasting models typically exhibit horizontal grid spacings
in the range of 1~- 20~km. Typically, within a wind farm, several
wind turbines are contained within the footprint area of one such model grid
box. Conceptually, the parameterization can be applied down to grid spacings
as small as a wind turbine rotor diameter, but not smaller. 

As mentioned earlier, in a future version of the parameterization it will be
possible to specify smaller horizontal grid spacings by generalizing the
circle segment aera integral $I$ to allow also the vertical grid faces to intersect
with the rotor aera -- at the moment only the horizontal grid faces are
allowed to do this. With that, LES-Simulations of wind farms with grid
distances well below 100~m should be possible, resolving also gap- and wake
flows inbetween the wind turbines. However, then the new task arises
to implement the generation of subscale TKE and gridscale vortical motion,
caused by the spinning rotor blades.

\section{Idealized simulation for an exemplary large wind farm}
\label{sec:ideal}

\begin{figure*}[t]
  \centering
  \parbox{\linewidth*\real{0.96}}{
%%% case: MULTIBRID-M5000_02.25e-6_turb2_Cd0.0002_renorm_openbcx_periy_fixedinflow_10ms_tkeprod
  \includegraphics[width=\linewidth,trim=60 250 50 330,clip=]{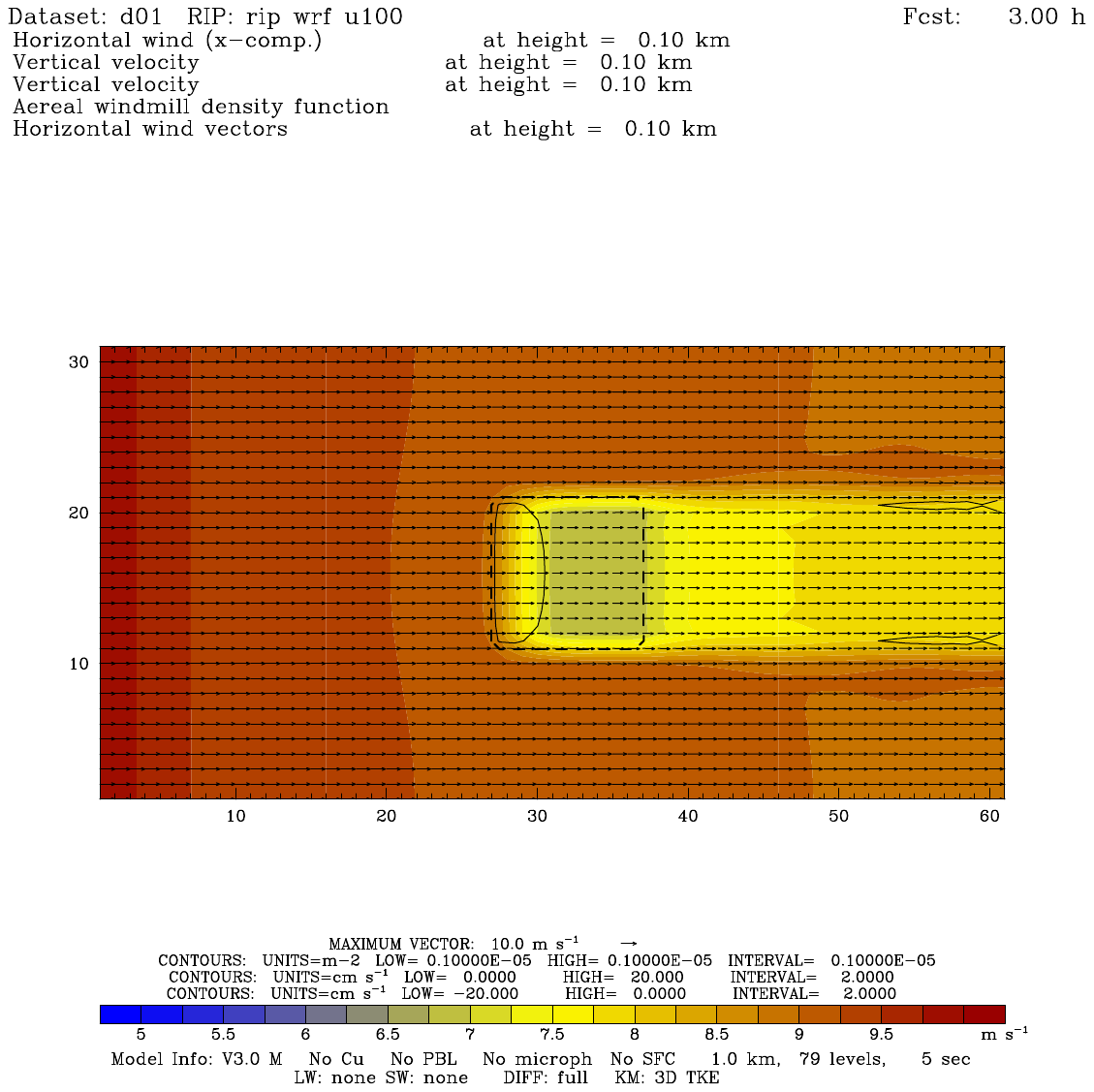}\\
  \includegraphics[width=\linewidth,trim=60 148 50 673,clip=]{rip_wrf_u100_0300}
         }\\[1em]
  \caption{\label{fig:3a}Horizontal cross section of the wind field at $z=$
    100~m AGL after 3~h simulation time. Arrows: $u$ and $v$. Color shades: $u$.
    Black contour line: $w$~= 2~cm/s. The $x$- and $y$ axes are labeled in km.}
\end{figure*}

\begin{figure*}[t]
  \centering
  \parbox{\linewidth*\real{0.96}}{
%%% case: MULTIBRID-M5000_02.25e-6_turb2_Cd0.0002_renorm_openbcx_periy_fixedinflow_10ms_tkeprod
  \includegraphics[width=\linewidth,trim=60 250 50 330,clip=]{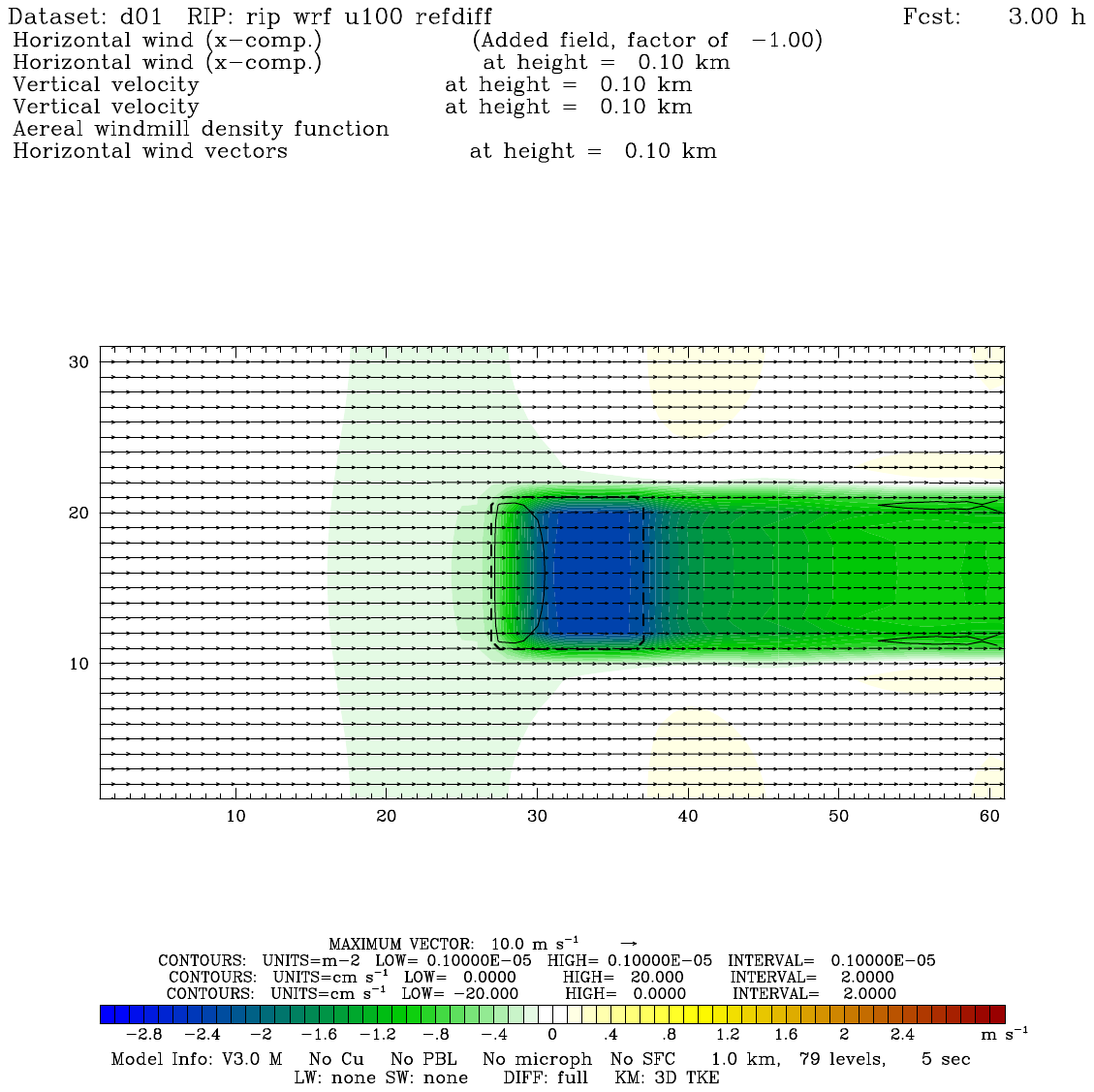}\\
  \includegraphics[width=\linewidth,trim=60 148 50 673,clip=]{rip_wrf_u100_refdiff_0300}
         }\\[1em]
  \caption{\label{fig:3b}Same as \abb{fig:3a}, but the
    color shades denote $u-u_{ref}$ (difference to reference model run without wind turbines).}
  \vspace*{1em}
%\end{figure*}
%
%\begin{figure*}
%  \centering
  \includegraphics[width=\linewidth*\real{0.9},trim=40 156 10 245,clip=]{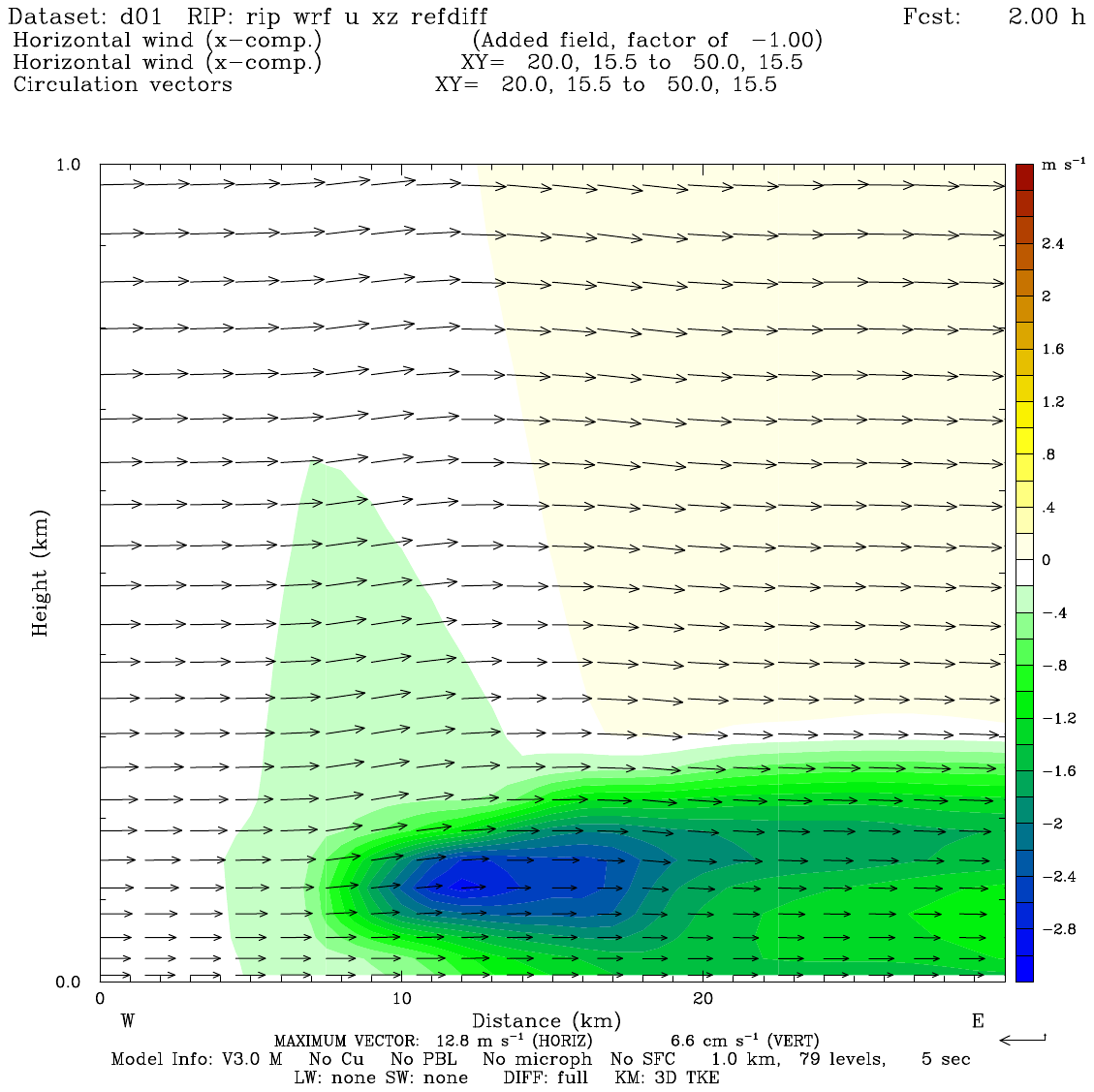}\\[1em]
  \caption{\label{fig:4}$x$-$z$-cross section through the center of the wind farm of the difference of $u$ to a
    control simulation without wind turbine drag, after 3~h simulation time. Axis units are in km. 
    On the $x$-axis, the label ''0'' corresponds to 20~km and
    ''30'' to 50~km. The wind farm boundaries are at 27~km (''7'') and 37~km (''17'').}
\end{figure*}

The above parameterization of wind turbine induced drag has been implemented into the
well-established mesoscale Weather Research and Forecast Model (WRF)
version~3.0 from the National Center for Atmospheric Research (NCAR).

To test the parameterization as well as to investigate the influence of a
wind farm on atmospheric boundary layer flow speed, a simple yet instructive
idealized test case has been set up. An exemplary large wind farm of 
225~wind turbines on flat terrain, evenly distributed over an area of 10~x 10~km$^2$ ($f=$
0.0000025~m$^{-2}$ within this area, $f=0$ outside), is centered within a model domain of 61~x 31~km$^2$.
The horizontal grid spacing is $\Delta x=$ 1~km. 80 vertical model levels
stretch up to an altitude of 8~km, with level spacing increasing from 16~m at
the lower boundary to about 250~m at the model top. 

The exemplary power output curve $P(v_{rh})$ for the wind turbines has been taken from the
Multibrid M5000 (nominal power output 5~MW), which has a gear and starts to operate
at $v_{rh}\approx$ 4.2~\ms, has a comparatively high maximum $C_p\approx$ 0.48 and
$\eta_{elmech}\approx$ 0.9. $z_{rh}$ is 102~m and $R$ is 116~m. 
The shutdown-windspeed is 25~\ms.

Other specifications are periodic
boundary conditions to the North and South, fixed inflow conditions to the
West, open boundary conditions to the East on outflow, a Rayleigh damping layer from 5~km height to the model
top (damping of vertically propagating gravity waves and their reflection at the upper
rigid lid) and the use of a 
%3D Smagorinsky-type LES turbulence closure
3D TKE-based turbulence closure 
as well as surface friction specified by a constant drag coefficient $C_D=$~0.0002.

Horizontally homogeneous vertical profiles of $u$ (no directional shear) and $T$ are specified at
model startup, and pressure is initialized hydrostatically, disregarding
Coriolis force and geostrophic balance. In this way, the atmospheric flow is
kept up solely by its inertia and the constant inflow. The initial $u$-profile
follows a power-law formula with exponent 0.1, which is characteristic
of very smooth surfaces and rather stable stratification, and is depicted in
\abb{fig:2}. The profile is characterized by a strong increase of the
windspeed within the lowest 20~m and $u_{rh}=$ 10~\ms (westerly wind) at the
rotor hub height.
Temperature decreases linearily with height with a rate of 0.0065~K/m (stable stratification).

Note that, because Coriolis force and geostrophic balance are neglected, 
we cannot expect to see a change of the wind direction with time. This is left
to more realistic simulations in the near future. 

Horizontal cross sections of the resulting wind field ($u$, $v$ as vectors, $u$
additionally as color shades, $w$ as black contour lines) at $z=$ 100~m~AGL
(rotor center height) after 3~h simulation are shown in \abb{fig:3a}
and~\ref{fig:3b}. The color coding in \abb{fig:3a}
denotes the $u$-component itself, whereas in \abb{fig:3b}, colors denote the
difference to a reference simulation without wind turbines. Within the
wind farm (dashed line in the domain center) the windspeed is significantly lower than in the
surroundings. The effect of the wind turbine induced drag is further highlighted
by a vertical West-East-cross section through the center of
the model domain of the difference of $u$ to such of a control
simulation without wind turbine drag in \abb{fig:4}. The wind farm extends from $x$-coordinate 27~km
to 37~km with the rotor center height at 102~m. The grid scale windspeed
reduction is clearly visible, with a downstream extending wake region. Also, the
wind farm acts as a (semi-permeable) flow obstacle and there is
a tendency for flow-around and flow-over (not explicitly shown). 
$u$ is influenced up to a height of about 250~m by the wind farm.

If the vertical temperature- and windspeed stratification is more 
favorable for gravity waves than this test case is, one might
expect the wind farm to generate those waves above and behind the
farm. These are present in this simulation but not very
pronounced (peak vertical velocities~< 10~cm/s).

Finally,  time series of $u$ at different heights of a vertical column from within the wind farm
(solid lines) and from a location well outside the farm (dashed lines) are
presented in \abb{fig:5}. Within the farm, at height levels intersecting with
the rotor area (black, red and blue),
the windspeed reduction after about 30~min stabilizes at about 20~-- 25~\% compared to undisturbed
outside locations, and even about 150~m above the upper rotor tips there is a
slight windspeed reduction. 

As mentioned earlier, the new parameterization acts solely on the grid-scale
(1~km) flow motion and cannot resolve the actual complex windfield at each
single wind turbine. However, we
assume that the parameteterized wind reduction is correct for larger wind farms in
an average sense and might be already useful to determine the bulk feedback of wind
farms on the impinging atmospheric flow. A generalization to allow for horizontal grid
spacings smaller than the rotor aera is envisioned. 

\onecolumn

\begin{figure}
  \centering
%%% case: MULTIBRID-M5000_02.25e-6_turb2_Cd0.0002_renorm_openbcx_periy_fixedinflow_10ms_tkeprod
  \includegraphics[width=\linewidth*\real{0.85},trim=60 0 45 0,clip=]{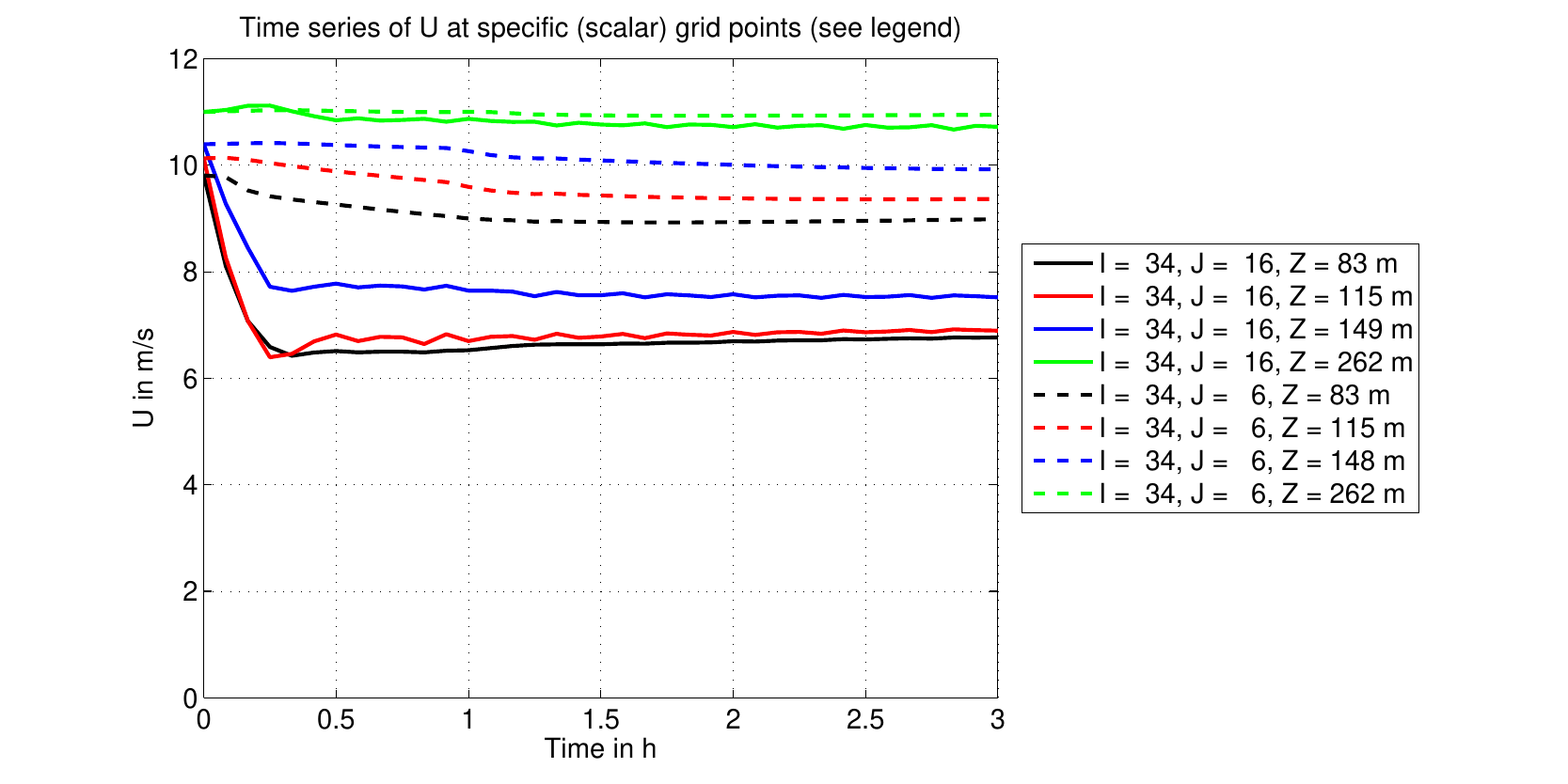}\\[1em]
  \caption{\label{fig:5}Time series of $u$ at selected grid points (see
    legend, coordinates are in km). The solid curves represent gridpoints with
    horizontal positions within the wind farm, the dashed curves are from points
    well outside the wind farm to represent the more or less undisturbed
    flow. The black, red and blue curves are from height levels intersecting
    the rotor area, the green curve is from above the wind turbines.}
\end{figure}

\begin{multicols}{2}

\section{Discussion and conclusions}
\label{sec:conc}

A simple parameterziation has been developed, which enables to simulate 
the feedback of wind power generation to the
atmospheric flow in the framework of a state-of-the-art NWP-model (e.g., WRF).

The presented first idealized case study shows the
reduction effect of a wind farm on the grid-scale wind speed (in this case,
reduction of
up to 20~- 25~\% within the wind farm and a notable influence well beyound the
farm area and wind turbine height). These are promising results with respect to
the determination of wind statistics from NWP models.
However, the question
remains, how the average wind speed within a farm correllates with the ''apparent'' windspeed at
each single wind turbine, important for the total power output of the farm. The latter is mainly determined
by gap- and wake flows and the turbine position in
relation to other turbines and the wind direction and which can be larger or
smaller than the grid-scale value of the NWP model. Commonly, computationally
very expensive CFD-methods are employed to simulate such flow features, but these
lack the feedback to the impinging flow.

Our next step will be to determine the magnitude of the bulk influence of large wind farms on the
impinging atmospheric flow by means of real-case simulations in NWP-mode.
 
For now, the horizontal grid spacing has to be equal or larger than the rotor diameter, so that
wind turbines are ''subscale'' flow obstacles. 
As mentioned earlier, in a future version it is envisioned to generalize the simple
parameterization in a way to allow horizontal grid spacings to be smaller than the
rotor diameter, which would enable us to conduct LES-simulations with the WRF
model which resolve wake- and gap flows within the wind farm.

\ifnatbib
\bibliographystyle{ametsoc} %% mit natbib
\else
\bibliographystyle{ewec}   %% ohne natbib
\fi
\bibliography{windliteratur}

\end{multicols}

\end{document}